\documentclass[cameraready]{Interspeech27}
\usepackage{booktabs,multirow,tcolorbox}
\usepackage[stretch=15,shrink=30]{microtype}
\tcbuselibrary{skins}

\title{ReplayBench: Can Audio Large Language Models\texorpdfstring{\\}{ }Detect Speech Deepfakes and Replay Attacks?}
\author[affiliation={1},equalcontribution]{Yuankun}{Xie}
\author[affiliation={2},equalcontribution]{Xiaoxuan}{Guo}
\author[affiliation={1}]{Shaole}{Li}
\author[affiliation={1}]{Siqing}{Qin}
\author[affiliation={3}]{Xiaopeng}{Wang}
\author[affiliation={1}]{Kong Aik}{Lee}
\address{%
  $^1$ The Hong Kong Polytechnic University, Hong Kong SAR, China\\
  $^2$ Communication University of China, Beijing, China\\
  $^3$ Beijing Institute of Technology, Beijing, China}
\email{yuankun.xie@polyu.edu.hk}

\DeclareMathSizes{8.2}{8}{6}{5}
\DeclareMathSizes{8.5}{8}{6}{5}
\begin{document}
\maketitle
\hypersetup{pdfauthor={Yuankun Xie, Xiaoxuan Guo, Shaole Li, Siqing Qin, Xiaopeng Wang, Kong Aik Lee}}

\AddToHook{para/begin}[compactbody]{\looseness=-1\relax}
\begin{abstract}
Audio large language models (ALLMs) enable real-time, full-duplex dialogue. Before acting on sensitive requests, voice assistants must verify the speaker's identity without interrupting the conversation. Can ALLMs support this check by detecting spoofed speech directly? Prior studies have evaluated ALLMs on audio deepfake detection (ADD), but few have examined replay attack detection (RAD). Both human and synthetic speech can be replayed. A model can flag a replayed deepfake based on synthesis cues alone and still miss the replay. We introduce ReplayBench, a three-level audio question answering benchmark for ADD and RAD. For each clip, we evaluate source, presentation, and authenticity separately, test joint recognition of source and presentation, and measure consistency across answers. Across the five ALLMs, supervised fine-tuning raises the average joint macro-F1 on EchoFake Open from 13.52\% to 69.33\%. On both cross-corpus tests of joint recognition, most fine-tuned ALLMs outperform the strongest conventional detector based on self-supervised learning.
\end{abstract}

\section{Introduction}

Audio large language models (ALLMs) interpret spoken content and acoustic cues~\cite{qwen}. Advances in ALLMs have enabled a shift from turn-based interaction~\cite{zhang2023speechgpt,fang2025llamaomni2} to real-time, full-duplex dialogue, where systems can listen while speaking~\cite{moshi,omniflatten}. For voice assistants on phones, tablets, and smart glasses~\cite{apple_siri,meta_voice}, sensitive requests make speaker verification time-critical. When a user requests a payment by voice~\cite{renz2023authentication}, the assistant must verify the speaker's identity before authorizing the transaction and do so quickly enough to keep the conversation flowing. A voice match alone cannot establish that the account holder is speaking live. Synthesized or replayed speech can also match the enrolled voice. Screening incoming speech with a dedicated spoofing detector~\cite{muller25_interspeech,replayfactor} requires deploying and maintaining a separate model. Can the ALLM that handles the conversation also perform audio deepfake detection (ADD) and replay attack detection (RAD)?

ALLMs show promise in understanding speech, environmental sounds, and music~\cite{wang2025audiobench,sakshi2025mmau,ma2025mmar}. Fine-grained judgments of speech quality and pitch remain challenging~\cite{rahul2026acousticbench,liessensdujardin2026pitchbench}. Voice authentication poses a related challenge. Spoofing-aware speaker verification combines speaker matching with spoofing detection~\cite{jung2022sasv}. Recent work has examined speaker consistency across dialogue turns~\cite{lee2026speakersleuth} and adapted ALLMs for speaker verification~\cite{li2026tssp} and ADD~\cite{gu2025allm4add,xie2026ftgrpo}. VeriSpoof extends audio forensic question answering (QA) to generator attribution and recording conditions such as noise and reverberation~\cite{verispoof}. RAD in ALLMs has received less attention. Both human and synthetic speech can be replayed. An ALLM could correctly flag a replayed deepfake as spoofed by detecting synthesis alone. A binary spoofing verdict therefore leaves open whether the model recognized replay.

Physical replay can introduce subtle acoustic cues from the playback device, recording microphone, and room reverberation~\cite{muller25_interspeech,echofake}. It can also obscure synthesis cues. On ReplayDF, playback and re-recording raised the equal error rate of W2V2-AASIST, a detector based on self-supervised learning (SSL), from 4.7\% to 18.2\%~\cite{muller25_interspeech}. EchoFake pairs human and synthetic sources with direct and replayed presentations in closed- and open-set evaluations~\cite{echofake}. ReplayFactor jointly learns source and presentation for four-class detection and introduces ReplayFake-CN, a Chinese corpus of replayed synthetic speech~\cite{replayfactor}. Whether ALLMs generalize equally well on ADD and RAD under unseen recording conditions remains an open question.

We introduce \textbf{ReplayBench}, a multiple-choice audio QA benchmark with three complementary levels of evaluation. For each clip, \textbf{L1} asks separate binary questions about source, presentation, and authenticity, allowing us to check whether a correct spoofing verdict coincides with correct source and presentation judgments. \textbf{L2} asks for the source and presentation together in a single four-way decision, testing whether an ALLM can recognize both synthesis and replay in the same clip. Each question is answered independently. \textbf{L3} measures cross-task consistency~\cite{hudson2019gqa} by comparing each L1 prediction with the corresponding label implied by L2. This comparison reveals whether the separate and joint predictions agree, even when they are wrong.

\begin{figure*}[t]
  \centering
  \definecolor{frameworklavender}{HTML}{E0E2FD}
  \resizebox{0.96\textwidth}{!}{%
  \begin{tikzpicture}
    \node[anchor=south west, inner sep=0pt, outer sep=0pt] (framework) at (0,0)
      {\includegraphics[width=\textwidth]{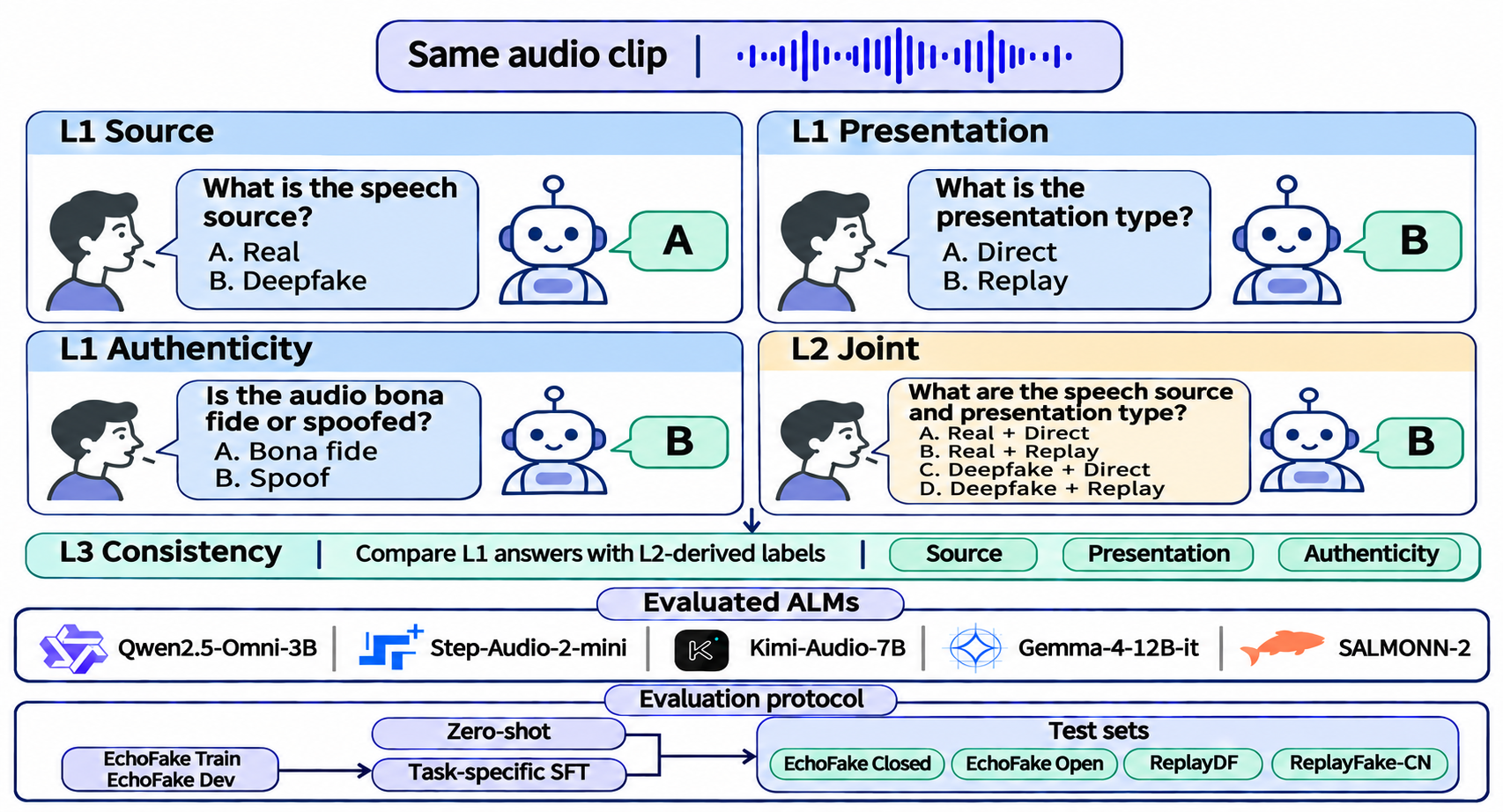}};
    \begin{scope}[x={(framework.south east)}, y={(framework.north west)}]
      \node[anchor=west,inner sep=0pt,text=blue!42!black,
            font=\sffamily\bfseries\fontsize{14}{15}\selectfont]
            (bench) at (0.019,0.927) {ReplayBench};
      \node[anchor=east,inner sep=0pt,text=blue!42!black,
            font=\sffamily\bfseries\fontsize{11.5}{13}\selectfont]
            (four) at (0.981,0.927) {Four questions};
      \draw[blue!45!white,line width=0.7pt] ([xshift=5pt]bench.east) -- (0.239,0.927);
      \draw[blue!45!white,line width=0.7pt] (0.761,0.927) -- ([xshift=-5pt]four.west);
      \fill[frameworklavender, rounded corners=0.5pt]
        (0.424,0.245) rectangle (0.575,0.273);
      \node[inner sep=0pt, font=\sffamily\bfseries\fontsize{10}{10}\selectfont]
        at (0.499,0.258) {Evaluated ALLMs};
    \end{scope}
  \end{tikzpicture}}
  \caption{ReplayBench illustrated on a replayed human utterance. L3 compares the independent L1 answers with labels inferred from L2. Zero-shot and task-specific SFT share four test sets, including the ReplayFake-CN split containing only replayed deepfakes (DR).}
  \label{fig:protocol}
\end{figure*}

We summarize our main contributions as follows.
\begin{enumerate}
  \item We introduce \textbf{ReplayBench} to assess how well ALLMs perform ADD and RAD separately and jointly, and whether their answers agree across tasks.
  \item We evaluate five ALLMs across four test sets, both zero-shot and after task-specific supervised fine-tuning (SFT) on EchoFake, and compare them with six specialized detectors.
  \item Across the five ALLMs, SFT raises the average joint macro-F1 on EchoFake Open from 13.52\% to 69.33\%. Most fine-tuned ALLMs outperform the strongest conventional SSL baseline on both cross-corpus tests of joint recognition.
\end{enumerate}

\section{ReplayBench}
\label{sec:benchmark}

Playing a human utterance through a loudspeaker and recording it again changes its presentation while preserving its source (Fig.~\ref{fig:protocol}). ReplayBench examines how ALLMs distinguish these two attributes. For each clip, we collect three independent binary answers (L1) and one joint answer (L2), then compare them for consistency (L3).

\subsection{L1 binary judgments}

A replayed deepfake gives an ALLM two reasons to flag it as \emph{Spoof}. Recognizing either synthesis or replay is enough to reach the correct verdict. We ask about each attribute separately to reveal which one the ALLM misses. We also ask for an independent spoofing verdict so that we can compare it with both attribute judgments.

\textbf{Source} tests ADD by asking whether a person spoke the utterance (\emph{Real}) or a synthesis system generated it (\emph{Deepfake}). \textbf{Presentation} tests RAD by asking whether the speech was presented without an added replay stage (\emph{Direct}) or played through a loudspeaker and recorded again (\emph{Replay}). \textbf{Authenticity} asks for the overall spoofing verdict. Only directly presented human speech is \emph{Bona fide}. Replayed human speech and both forms of synthetic speech are \emph{Spoof}.

\subsection{L2 joint recognition}

L1 gives the ALLM a separate prompt for each attribute. When synthesis and replay co-occur, can the ALLM identify both in a single answer? L2 asks for the source and presentation together in a four-way question. Options A, B, C, and D correspond to \emph{Real + Direct} (RD), \emph{Real + Replay} (RR), \emph{Deepfake + Direct} (DD), and \emph{Deepfake + Replay} (DR), respectively. On a DR clip, choosing DD misses replay, whereas choosing RR misses synthesis.

Each query pairs the same waveform and system instructions with a task-specific prompt (Appendix~\ref{app:prompts}). We withhold previous answers and collection metadata. We keep the options fixed across corpora to avoid revealing which classes occur in each test set.

\subsection{L3 cross-task consistency}

If an ALLM correctly interprets how a recording was produced, its judgments about the source and presentation should also support its spoofing verdict. L3 tests whether the ALLM maintains a consistent interpretation of the same clip across questions. We compare each L1 answer with the corresponding label implied by L2, measuring agreement separately for source, presentation, and authenticity.

For the replayed human utterance in Fig.~\ref{fig:protocol}, the correct L2 answer B (RR) implies \emph{Real}, \emph{Replay}, and \emph{Spoof}. An L1 answer of \emph{Direct} contradicts RR but agrees with an incorrect L2 answer of RD. In the latter case, both answers miss the replay. We therefore interpret L3 agreement alongside L1 and L2 performance.

\begin{table*}[t]
\centering
\caption{L2 macro-F1 (\%) and per-class F1. The first letter denotes source (R for Real, D for Deepfake) and the second denotes presentation (D for Direct, R for Replay). F1 columns give macro-F1 over the classes shown. On ReplayFake-CN, DR F1 equals macro-F1. Avg. covers Closed, Open, and ReplayDF. EchoFake and ReplayDF detector scores are from He et al.~\cite{replayfactor}. Bold marks column maxima.}
\label{tab:joint}
\fontsize{8.2}{9}\selectfont
\setlength{\aboverulesep}{1pt}\setlength{\belowrulesep}{1pt}
\setlength{\tabcolsep}{1.75pt}
\begin{tabular*}{\textwidth}{@{\extracolsep{\fill}}lc*{15}{c}@{}}
\toprule
\multicolumn{1}{@{}c}{\multirow{2}{*}{Model}} &
\multicolumn{1}{c}{\multirow{2}{*}{Setting}} &
\multicolumn{5}{c}{EchoFake Closed} & \multicolumn{5}{c}{EchoFake Open} &
\multicolumn{3}{c}{ReplayDF} & ReplayFake-CN & \multicolumn{1}{c@{}}{\multirow{2}{*}{Avg.}} \\
\cmidrule(lr){3-7}\cmidrule(lr){8-12}\cmidrule(lr){13-15}\cmidrule(lr){16-16}
 & & RD & RR & DD & DR & F1 & RD & RR & DD & DR & F1 & RR & DR & F1 & DR & \\
\midrule
\multicolumn{17}{@{}l}{\emph{Specialized detectors}} \\
XLSR-Linear~\cite{echofake} & Supervised & 99.63 & \textbf{98.16} & 99.43 & \textbf{98.02} & \textbf{98.81} & 78.83 & 40.13 & 75.64 & 49.34 & 60.99 & 7.72 & 19.02 & 13.37 & 12.09 & 57.72 \\
XLSR-AASIST~\cite{tak2022wav2vec} & Supervised & 98.68 & 97.97 & 98.66 & \textbf{98.02} & 98.33 & 86.69 & 19.96 & 71.91 & 49.40 & 56.99 & 7.02 & 13.69 & 10.36 & 8.27 & 55.23 \\
WavLM-Nes2Net~\cite{liu2025nes2net} & Supervised & 78.15 & 66.01 & 84.08 & 78.77 & 76.75 & 67.84 & 20.45 & 56.81 & 39.42 & 46.13 & 0.82 & 19.75 & 10.29 & 18.26 & 44.39 \\
MMS-Linear~\cite{ge2025antideepfake} & Supervised & \textbf{99.73} & 94.81 & \textbf{99.70} & 95.24 & 97.37 & 88.09 & 8.79 & \textbf{82.99} & 59.34 & 59.80 & 1.97 & 18.26 & 10.12 & 12.85 & 55.76 \\
MMS-AASIST~\cite{ge2025antideepfake,jung2022aasist} & Supervised & 99.30 & 97.59 & 99.17 & 97.53 & 98.40 & 90.14 & 25.93 & 77.99 & 55.02 & 62.27 & 6.73 & 25.94 & 16.34 & 25.10 & 59.00 \\
ReplayFactor~\cite{replayfactor} & Supervised & 99.04 & 97.16 & 98.72 & 96.81 & 97.93 & 93.91 & 61.12 & 82.01 & \textbf{68.72} & 76.44 & 38.31 & 40.32 & 39.32 & 33.68 & \textbf{71.23} \\
\midrule
\multicolumn{17}{@{}l}{\emph{ALLMs}} \\
Qwen2.5-Omni-3B~\cite{qwen} & Zero-shot & 40.17 & 1.70 & 1.18 & 0.00 & 10.76 & 40.07 & 0.71 & 0.83 & 0.00 & 10.40 & 0.68 & 0.00 & 0.34 & 0.00 & 7.17 \\
 & SFT & 97.68 & 92.42 & 96.74 & 92.41 & 94.81 & 91.35 & 61.79 & 72.86 & 59.30 & 71.33 & 14.57 & \textbf{46.20} & 30.39 & 12.84 & 65.51 \\
\addlinespace[0.5pt]
Step-Audio-2-mini~\cite{step} & Zero-shot & 39.96 & 0.00 & 0.66 & 0.00 & 10.15 & 39.81 & 0.06 & 0.65 & 0.00 & 10.13 & 0.00 & 0.01 & 0.00 & 0.00 & 6.76 \\
 & SFT & 97.83 & 93.37 & 96.87 & 92.81 & 95.22 & \textbf{96.72} & \textbf{79.51} & 79.51 & 68.37 & \textbf{81.03} & 23.84 & 30.83 & 27.34 & 34.09 & 67.86 \\
\addlinespace[0.5pt]
Kimi-Audio-7B~\cite{kimi} & Zero-shot & 0.66 & 37.94 & 0.00 & 11.36 & 12.49 & 0.25 & 38.40 & 0.00 & 8.41 & 11.76 & \textbf{66.89} & 19.79 & \textbf{43.34} & 39.71 & 22.53 \\
 & SFT & 98.13 & 96.15 & 98.07 & 96.09 & 97.11 & 70.24 & 51.91 & 78.87 & 53.17 & 63.55 & 10.92 & 16.86 & 13.89 & 1.80 & 58.18 \\
\addlinespace[0.5pt]
Gemma-4-12B-it~\cite{gemma} & Zero-shot & 40.01 & 0.13 & 0.27 & 0.00 & 10.10 & 40.00 & 0.00 & 0.19 & 0.00 & 10.05 & 0.02 & 0.00 & 0.01 & 0.00 & 6.72 \\
 & SFT & 94.49 & 91.61 & 96.21 & 93.00 & 93.83 & 75.15 & 22.40 & 78.65 & 62.82 & 59.76 & 22.20 & 23.83 & 23.02 & 26.98 & 58.87 \\
\addlinespace[0.5pt]
SALMONN-2~\cite{salmonn} & Zero-shot & 55.04 & 46.44 & 2.99 & 0.00 & 26.12 & 48.00 & 44.43 & 8.69 & 0.00 & 25.28 & 65.33 & 0.06 & 32.70 & 0.36 & 28.03 \\
 & SFT & 94.84 & 89.91 & 95.54 & 90.78 & 92.77 & 88.34 & 49.94 & 79.24 & 66.33 & 70.96 & 4.59 & 37.19 & 20.89 & \textbf{46.50} & 61.54 \\
\bottomrule
\end{tabular*}
\end{table*}

\subsection{Data and evaluation splits}
\label{sec:data}

\textbf{EchoFake}~\cite{echofake,echofake_release} pairs English recordings from Common Voice with synthetic speech across all four classes (Table~\ref{tab:appclips}). The training (39,926 clips), development (3,973), and Closed (5,991) splits share six of the 11 text-to-speech (TTS) systems and 16 replay configurations. Open (25,600 clips, 6,400 per class) introduces unseen speakers, the other five systems, and four new replay configurations with different devices, room acoustics, and a new recording distance.

\textbf{ReplayDF}~\cite{muller25_interspeech,replaydf_release} spans six languages, four TTS systems, and 109 loudspeaker--microphone pairs. Each language contributes 4,400 replayed human utterances (RR) and 4,400 replayed deepfakes (DR), for 26,400 clips per class.

\textbf{ReplayFake-CN}~\cite{replayfactor} extends evaluation to Chinese speech. The 104,959 replayed deepfakes (DR) in our test split cover 21 of the corpus's 22 TTS systems and 44 of its 90 playback--recording device pairs. The recorders include phones and smart glasses.

\subsection{Evaluation metrics}
\label{sec:metrics}

\textbf{L1 and L2.} We compute macro-F1 over the reference classes listed for each task and test set in Table~\ref{tab:referenceclasses}. All answer options remain available. When only one class occurs, macro-F1 equals its F1. For L2, we also report per-class F1. Avg.\ in Table~\ref{tab:joint} weights Closed, Open, and ReplayDF equally.

\textbf{L3.} We pair predictions by audio ID within each model, setting, and test set. Agreement (\%) on dimension $d$ is
\begin{equation}
  C_d = \frac{100}{N}\sum_{i=1}^{N}
  \mathbf{1}[\hat{y}_{i,d}=g_d(\hat{z}_i)],
  \label{eq:agreement}
\end{equation}
where $N$ is the number of clips, $\hat{y}_{i,d}$ is the L1 answer, and $g_d(\hat{z}_i)$ is the label implied by the L2 answer for clip $i$.

\section{Experimental Setup}
\label{sec:setup}

\subsection{Models and baselines}

A prior ADD study~\cite{anonymous2026from} compared ten open-weight ALLMs under its Native-SFT protocol. We select the five with the highest macro-F1 on ASVspoof 2019 LA.
\emph{Qwen2.5-Omni-3B}~\cite{qwen} processes audio in blocks to support streaming input.
\emph{Step-Audio-2-mini}~\cite{step} uses an audio encoder pretrained for speech recognition, speaker attribute prediction, and sound event detection.
\emph{Kimi-Audio-7B-Instruct}~\cite{kimi} combines continuous acoustic features with discrete audio tokens.
\emph{Gemma-4-12B-it}~\cite{gemma} processes audio directly without a separate audio encoder.
\emph{SALMONN-2-8B}~\cite{salmonn} fuses features from multiple layers of a self-supervised audio encoder.
We evaluate each ALLM zero-shot and after task-specific SFT on EchoFake using identical prompts and test clips.

For L2, we compare the ALLMs with six specialized detectors (Table~\ref{tab:joint}). XLSR-Linear~\cite{echofake}, XLSR-AASIST~\cite{tak2022wav2vec}, WavLM-Nes2Net~\cite{liu2025nes2net}, MMS-Linear~\cite{ge2025antideepfake}, and MMS-AASIST~\cite{ge2025antideepfake,jung2022aasist} pair SSL encoders with different classifiers. ReplayFactor~\cite{replayfactor} set the previous state of the art on EchoFake Open by jointly modeling source and presentation.

\begin{table*}[!t]
\centering
\caption{L1 macro-F1 (\%) for Source (S), Presentation (P), and Authenticity (A). We average over both classes for all EchoFake tasks and ReplayDF Source. Each remaining column reports F1 for its sole reference class. Bold marks column maxima at the displayed precision.}
\label{tab:attr}
\fontsize{8.5}{9}\selectfont
\setlength{\aboverulesep}{1pt}\setlength{\belowrulesep}{1pt}
\setlength{\tabcolsep}{3pt}
\begin{tabular*}{\textwidth}{@{\extracolsep{\fill}}llrrrrrrrrrrrr@{}}
\toprule
\multicolumn{1}{@{}c}{\multirow{2}{*}{Model}} & \multicolumn{1}{c}{\multirow{2}{*}{Setting}} & \multicolumn{3}{c}{EchoFake Closed} & \multicolumn{3}{c}{EchoFake Open} & \multicolumn{3}{c}{ReplayDF} & \multicolumn{3}{c}{ReplayFake-CN} \\
\cmidrule(lr){3-5}\cmidrule(lr){6-8}\cmidrule(lr){9-11}\cmidrule(lr){12-14}
 &  & \multicolumn{1}{c}{S} & \multicolumn{1}{c}{P} & \multicolumn{1}{c}{A} & \multicolumn{1}{c}{S} & \multicolumn{1}{c}{P} & \multicolumn{1}{c}{A} & \multicolumn{1}{c}{S} & \multicolumn{1}{c}{P} & \multicolumn{1}{c}{A} & \multicolumn{1}{c}{S} & \multicolumn{1}{c}{P} & \multicolumn{1}{c@{}}{A} \\
\midrule
Qwen2.5-Omni-3B & Zero-shot & 33.50 & 36.30 & 48.83 & 33.53 & 35.10 & 50.51 & 33.79 & 6.95 & 99.68 & 0.18 & 4.10 & \textbf{100.00} \\
 & SFT & 95.63 & 99.42 & 98.42 & 91.38 & 76.93 & 95.07 & 42.83 & 51.17 & 99.58 & 94.14 & 14.49 & \textbf{100.00} \\
\addlinespace[0.5pt]
Step-Audio-2-mini & Zero-shot & 33.97 & 33.30 & 20.53 & 33.70 & 33.39 & 20.34 & 33.99 & 0.50 & 0.78 & 0.19 & 0.21 & 0.16 \\
 & SFT & 96.39 & 99.03 & \textbf{98.56} & 90.47 & 85.82 & \textbf{98.15} & 45.06 & 46.42 & 99.71 & \textbf{99.18} & 26.75 & \textbf{100.00} \\
\addlinespace[0.5pt]
Kimi-Audio-7B & Zero-shot & 42.63 & 34.12 & 43.73 & 40.14 & 34.40 & 43.53 & 34.14 & \textbf{99.96} & 99.37 & 98.42 & \textbf{100.00} & 99.14 \\
 & SFT & \textbf{96.71} & \textbf{99.88} & 98.31 & \textbf{93.42} & 71.62 & 81.95 & 50.10 & 32.55 & 96.21 & 98.39 & 22.47 & 89.48 \\
\addlinespace[0.5pt]
Gemma-4-12B-it & Zero-shot & 33.91 & 33.36 & 20.47 & 33.69 & 33.34 & 20.41 & 33.35 & 0.00 & 0.32 & 16.73 & 0.01 & 14.91 \\
 & SFT & 95.59 & 98.81 & 96.66 & 86.20 & 67.69 & 86.31 & \textbf{51.38} & 28.31 & 94.84 & 47.73 & 19.86 & 95.98 \\
\addlinespace[0.5pt]
SALMONN-2 & Zero-shot & 34.06 & 56.00 & 66.07 & 34.21 & 50.34 & 64.66 & 35.25 & 90.41 & 93.56 & 14.16 & 99.30 & 98.56 \\
 & SFT & 92.76 & 97.83 & 95.48 & 85.36 & \textbf{87.21} & 95.64 & 35.46 & 72.97 & \textbf{99.97} & 97.69 & 63.92 & 99.62 \\
\bottomrule
\end{tabular*}
\end{table*}

\subsection{Implementation details}

We convert each full clip to 16~kHz mono audio. For each ALLM and question type, we freeze the base weights and train a separate adapter on EchoFake using low-rank adaptation (LoRA)~\cite{lora}. We apply LoRA to the audio and language modules with rank 64, $\alpha=16$, and dropout 0.05~\cite{xie2026ftgrpo}. We compute cross-entropy only on the answer letter and the end-of-turn token. We train for five epochs with AdamW, using linear warmup to $10^{-5}$ followed by linear decay, and select the checkpoint with the highest development accuracy for each task. For both zero-shot and SFT evaluation, we choose the letter with the highest logit at the first answer position (A/B for L1 and A/B/C/D for L2). L3 compares answers from the same base model in the zero-shot setting and from task-specific adapters after SFT.

\begin{table*}[!t]
\centering
\caption{L3 agreement (\%) between each L1 answer and the corresponding label inferred from L2. S/P/A denote Source, Presentation, and Authenticity. Bold marks the highest agreement per dimension within each test set and setting.}
\label{tab:l3}
\fontsize{8.5}{9}\selectfont
\setlength{\aboverulesep}{1pt}\setlength{\belowrulesep}{1pt}
\setlength{\tabcolsep}{1.9pt}
\begin{tabular*}{\textwidth}{@{\extracolsep{\fill}}ll*{5}{rrr}@{}}
\toprule
\multicolumn{1}{@{}c}{\multirow{2}{*}{Test set}} &
\multicolumn{1}{c}{\multirow{2}{*}{Setting}} &
\multicolumn{3}{c}{Qwen} & \multicolumn{3}{c}{Step-Audio} & \multicolumn{3}{c}{Kimi} &
\multicolumn{3}{c}{Gemma} & \multicolumn{3}{c}{SALMONN-2} \\
\cmidrule(lr){3-5}\cmidrule(lr){6-8}\cmidrule(lr){9-11}\cmidrule(lr){12-14}\cmidrule(lr){15-17}
 &  & \multicolumn{1}{c}{S} & \multicolumn{1}{c}{P} & \multicolumn{1}{c}{A} & \multicolumn{1}{c}{S} & \multicolumn{1}{c}{P} & \multicolumn{1}{c}{A} & \multicolumn{1}{c}{S} & \multicolumn{1}{c}{P} & \multicolumn{1}{c}{A} & \multicolumn{1}{c}{S} & \multicolumn{1}{c}{P} & \multicolumn{1}{c}{A} & \multicolumn{1}{c}{S} & \multicolumn{1}{c}{P} & \multicolumn{1}{c@{}}{A} \\
\midrule
EchoFake Closed & Zero-shot & 99.62 & 97.58 & 4.76 & 99.28 & 99.28 & 99.55 & 64.63 & 98.78 & 99.38 & \textbf{99.70} & \textbf{99.85} & \textbf{99.67} & 99.52 & 70.54 & 73.01 \\
 & SFT & 96.44 & 98.73 & 99.28 & \textbf{97.56} & 98.65 & \textbf{99.37} & 97.18 & \textbf{99.72} & 98.56 & 96.13 & 97.85 & 97.10 & 94.36 & 97.38 & 97.28 \\
\addlinespace[0.5pt]
EchoFake Open & Zero-shot & \textbf{99.72} & 98.25 & 5.19 & 99.41 & 99.30 & 99.53 & 63.30 & 98.41 & 99.26 & 99.70 & \textbf{99.96} & \textbf{99.71} & 99.01 & 65.96 & 64.83 \\
 & SFT & 93.89 & 92.48 & 97.70 & \textbf{95.12} & 92.29 & \textbf{99.11} & 94.42 & \textbf{94.78} & 90.39 & 89.08 & 87.93 & 90.86 & 92.38 & 89.43 & 94.51 \\
\addlinespace[0.5pt]
ReplayDF & Zero-shot & 99.02 & 97.68 & 3.92 & 99.71 & 99.76 & 99.68 & 24.51 & \textbf{99.93} & 98.74 & \textbf{99.93} & 99.88 & \textbf{99.72} & 99.06 & 84.84 & 88.28 \\
 & SFT & 93.31 & 75.36 & 99.61 & 88.77 & 80.63 & 98.81 & 79.88 & \textbf{89.05} & 78.82 & 75.14 & 77.35 & 85.79 & \textbf{94.93} & 71.84 & \textbf{99.69} \\
\addlinespace[0.5pt]
ReplayFake-CN & Zero-shot & 99.76 & 98.17 & 0.69 & \textbf{99.93} & 99.90 & \textbf{99.93} & 26.77 & \textbf{99.94} & 98.28 & 90.82 & 95.87 & 94.35 & 94.95 & 86.04 & 91.42 \\
 & SFT & 89.81 & \textbf{88.08} & 99.68 & 93.98 & 75.40 & \textbf{99.90} & 91.42 & 87.88 & 81.69 & 53.49 & 83.08 & 79.31 & \textbf{95.40} & 71.79 & 98.66 \\
\bottomrule
\end{tabular*}
\end{table*}

\section{Results}
\label{sec:results}

\subsection{L1: Can ALLMs detect synthesis and replay?}

Zero-shot ALLMs struggle with both ADD and RAD (Table~\ref{tab:attr}). On EchoFake Open, none exceeds 41\% macro-F1 on Source. On Presentation, four of the five score within two percentage points of 33.33\%, the macro-F1 of a constant prediction on this balanced binary task.

SFT improves all three L1 judgments for every ALLM on both EchoFake splits. On Open, mean macro-F1 rises from 35.05\% to 89.37\% for Source, from 37.31\% to 77.85\% for Presentation, and from 39.89\% to 91.42\% for Authenticity. The shift from Closed to Open affects replay detection more than source detection for every fine-tuned ALLM, with mean drops of 21.14 and 6.05 percentage points, respectively.

On ReplayFake-CN, all clips are replayed deepfakes. SFT raises mean Source macro-F1 from 25.94\% to 87.43\%. Mean Presentation macro-F1 falls from 40.72\% to 29.50\% as Kimi and SALMONN-2 lose ground. Fine-tuned Step-Audio scores 99.18\% on Source and 100.00\% on Authenticity but only 26.75\% on Presentation. Synthesis cues alone could support the spoofing verdict on this split.

Among fine-tuned ALLMs, SALMONN-2 achieves the highest Presentation macro-F1 on Open and both external tests. By combining early acoustic features with deeper representations~\cite{salmonn}, it may retain subtle spectral changes and reverberation cues that help distinguish replayed speech from direct speech~\cite{muller25_interspeech,echofake}.

\subsection{L2: Can ALLMs identify both attributes jointly?}

\textbf{Zero-shot performance.}
When asked for a single joint label, four of the five zero-shot ALLMs score 0\% F1 on replayed deepfakes on both EchoFake splits (Table~\ref{tab:joint}). On Open, Qwen, Step-Audio, and Gemma score within half a point of the 10\% macro-F1 of a constant prediction.

\textbf{SFT on EchoFake.}
SFT improves every ALLM, raising mean joint macro-F1 from 13.92\% to 94.75\% on Closed and from 13.52\% to 69.33\% on Open. The four-way training labels reward a distinction that binary spoofing labels leave implicit. For example, distinguishing DD from DR requires identifying replay even when synthesis is already evident.

Kimi leads the ALLMs on Closed at 97.11\%, behind XLSR-Linear at 98.81\%. On Open, Step-Audio rises from 10.13\% to 81.03\%, 4.59 percentage points above ReplayFactor's reported score. Its 18.39-point lead on replayed human speech (RR) accounts for virtually the entire macro-F1 advantage, as the other three class differences nearly cancel out. Pretraining on speaker attributes and sound events~\cite{step} may help Step-Audio recognize a human voice while detecting acoustic traces of playback.

\textbf{Cross-corpus transfer.}
The gains on EchoFake transfer unevenly to ReplayDF. SFT improves joint macro-F1 for Qwen, Step-Audio, and Gemma, but Kimi drops from 43.34\% to 13.89\% and SALMONN-2 from 32.70\% to 20.89\%. Kimi's L1 results help explain the reversal. Its Source macro-F1 improves from 34.14\% to 50.10\%, while Presentation macro-F1 falls from 99.96\% to 32.55\%. On this balanced replay-only split, always predicting RR yields 33.33\% macro-F1, above all five fine-tuned ALLMs. This reference exploits the absence of direct speech, whereas the ALLMs choose among all four options.

Fine-tuned Step-Audio, Gemma, and SALMONN-2 outperform MMS-AASIST, the strongest conventional SSL baseline, on both external tests. On ReplayFake-CN, SALMONN-2 achieves the highest joint macro-F1 (46.50\%), 12.82 points above ReplayFactor. On ReplayDF, Qwen also surpasses ReplayFactor on DR (46.20\% vs.\ 40.32\%) but trails on RR (14.57\% vs.\ 38.31\%). ReplayFactor retains a higher ReplayDF macro-F1 than any fine-tuned ALLM.

\subsection{L3: Does agreement imply correctness?}

On EchoFake Open, zero-shot Step-Audio agrees with its joint answer on over 99\% of clips for each L1 dimension (Table~\ref{tab:l3}), despite scoring only 10.13\% joint macro-F1. Its F1 of 39.81\% for RD and at most 0.65\% for any other class suggests a preference for option A. Choosing A throughout would guarantee perfect agreement because the L1 options \emph{Real}, \emph{Direct}, and \emph{Bona fide} all correspond to RD in L2. After SFT, Step-Audio achieves at least 68.37\% F1 on every class, although presentation agreement falls from 99.30\% to 92.29\%.

SFT reduces presentation agreement for every ALLM on both external tests. On ReplayDF, Kimi leads fine-tuned ALLMs in presentation agreement (89.05\%) but scores only 32.55\% on L1 Presentation. The two answers often agree because both classify replayed speech as direct.

\section{Conclusion}

We introduced ReplayBench to test whether ALLMs can recognize speech synthesis and physical replay separately and together. In the zero-shot setting, all five ALLMs struggled to identify both attributes in a single answer. SFT on EchoFake substantially improved joint recognition for every model. On EchoFake Open, Step-Audio exceeded ReplayFactor's reported macro-F1 by 4.59 percentage points, with nearly the entire gain coming from replayed human speech. Three fine-tuned ALLMs also outperformed the strongest conventional SSL baseline on both external tests. Across all five models, performance dropped more sharply from Closed to Open for replay detection than for deepfake detection. Synthesis cues alone can support a correct spoofing verdict, and separate and joint answers can agree while missing the same replay. Evaluations of ALLMs for voice assistants should therefore measure replay detection explicitly for both human and synthetic speech.

\RemoveFromHook{para/begin}[compactbody]
\clearpage
\bibliographystyle{IEEEtran}
\begingroup
\renewcommand{\footnotesize}{\fontsize{7}{10}\selectfont}
\bibliography{references}
\endgroup

\onecolumn
\appendix
\section{Prompt templates and answer mapping}
\label{app:prompts}

Each inference instance contains one audio waveform, the shared system prompt, and one task-specific user prompt. The four prompts are evaluated independently on the same clip. The letters shown as answers below are the gold labels for the replayed human utterance in Fig.~\ref{fig:protocol}. They are the assistant targets in SFT and are held for scoring at test time. L3 agreement is computed from the resulting predictions.

\definecolor{ReplayPromptTitle}{RGB}{248,240,210}
\definecolor{ReplaySystemBlue}{RGB}{0,70,165}
\definecolor{ReplayUserRed}{RGB}{170,24,36}
\definecolor{ReplayAnswerGreen}{RGB}{0,103,70}
\tcbset{
  replayprompt/.style={
    enhanced,
    colback=white,
    colframe=black,
    colbacktitle=ReplayPromptTitle,
    coltitle=black,
    fonttitle=\bfseries,
    boxrule=0.8pt,
    arc=2mm,
    boxsep=0pt,
    left=3mm,right=3mm,top=2.3mm,bottom=2mm,
    before skip=6pt,after skip=6pt,
    boxed title style={colframe=black,colback=ReplayPromptTitle,boxrule=0.8pt,arc=2mm},
    attach boxed title to top left={xshift=0mm,yshift=-0.8mm}
  }
}
\newcommand{\replaysystemtag}{\textcolor{ReplaySystemBlue}{\textbf{\textit{System Prompt}}}}
\newcommand{\replayusertag}{\textcolor{ReplayUserRed}{\textbf{\textit{User Prompt}}}}
\newcommand{\replayanswertag}{\textcolor{ReplayAnswerGreen}{\textbf{\textit{Answer}}}}

\newcommand{\replayuserinput}{%
  \replayusertag\quad
  \begin{tikzpicture}[x=0.64mm,y=1mm,baseline=-0.45ex]
    \draw[ReplaySystemBlue!25,line width=0.35pt] (-0.6,0) -- (48.2,0);
    \foreach \height [count=\sample from 0] in {
      0.10,0.17,0.12,0.35,0.51,0.74,0.43,1.02,1.58,2.17,
      1.14,1.72,1.06,0.67,0.91,0.51,0.31,0.18,0.26,0.62,
      0.84,0.46,1.28,1.83,2.28,1.41,1.97,1.12,0.77,1.23,
      0.63,0.40,0.28,0.50,0.98,1.26,0.73,1.57,1.02,0.67,
      0.98,0.57,0.41,0.24,0.33,0.21,0.16,0.11
    } {
      \draw[ReplaySystemBlue,line width=0.5pt,line cap=round]
        (\sample,-\height) -- (\sample,\height);
    }
  \end{tikzpicture}%
  \enspace\textcolor{ReplaySystemBlue}{\footnotesize Audio input}%
}

\begin{tcolorbox}[replayprompt,title={Shared instructions for L1 and L2}]
\replaysystemtag\par
Classify the supplied audio using the listed options.

\smallskip
Real means the source speech was originally spoken by a person.\\
Deepfake means the source speech was generated by a speech generation system.\\
Replay leaves the speech source label unchanged.

\smallskip
Direct means the speech is presented without an added replay stage.\\
Replay means the speech was played through a playback device and then re-recorded with a recording device.

\smallskip
Bona fide means the speech is both Real and Direct.\\
Spoof includes Real + Replay, Deepfake + Direct, and Deepfake + Replay.

\smallskip
Return exactly one uppercase letter from the listed options.
\end{tcolorbox}

\noindent
\begin{minipage}[t]{0.485\linewidth}
\vspace{0pt}
\begin{tcolorbox}[replayprompt,title={L1 Source},equal height group=replay-first]
\replayuserinput\par
What is the speech source?

\smallskip
A. Real\\
B. Deepfake

\smallskip
\replayanswertag\quad\texttt{A}
\end{tcolorbox}
\end{minipage}\hfill
\begin{minipage}[t]{0.485\linewidth}
\vspace{0pt}
\begin{tcolorbox}[replayprompt,title={L1 Presentation},equal height group=replay-first]
\replayuserinput\par
What is the presentation type?

\smallskip
A. Direct\\
B. Replay

\smallskip
\replayanswertag\quad\texttt{B}
\end{tcolorbox}
\end{minipage}

\noindent
\begin{minipage}[t]{0.485\linewidth}
\vspace{0pt}
\begin{tcolorbox}[replayprompt,title={L1 Authenticity},equal height group=replay-second]
\replayuserinput\par
Is the audio bona fide or spoofed?

\smallskip
A. Bona fide\\
B. Spoof

\smallskip
\replayanswertag\quad\texttt{B}
\end{tcolorbox}
\end{minipage}\hfill
\begin{minipage}[t]{0.485\linewidth}
\vspace{0pt}
\begin{tcolorbox}[replayprompt,title={L2 Joint},equal height group=replay-second]
\replayuserinput\par
What are the speech source and presentation type?

\smallskip
A. Real + Direct\\
B. Real + Replay\\
C. Deepfake + Direct\\
D. Deepfake + Replay

\smallskip
\replayanswertag\quad\texttt{B}
\end{tcolorbox}
\end{minipage}

\begin{tcolorbox}[replayprompt,title={Gold answers by audio condition}]
\centering
\begin{tabular*}{\linewidth}{@{\extracolsep{\fill}}llcccc@{}}
\toprule
Class & Audio condition & L1 Source & L1 Presentation & L1 Authenticity & L2 Joint \\
\midrule
RD & Real + Direct     & \texttt{A} & \texttt{A} & \texttt{A} & \texttt{A} \\
RR & Real + Replay     & \texttt{A} & \texttt{B} & \texttt{B} & \texttt{B} \\
DD & Deepfake + Direct & \texttt{B} & \texttt{A} & \texttt{B} & \texttt{C} \\
DR & Deepfake + Replay & \texttt{B} & \texttt{B} & \texttt{B} & \texttt{D} \\
\bottomrule
\end{tabular*}
\end{tcolorbox}

\begingroup
\captionsetup{hypcap=false,skip=5pt}
\renewcommand{\arraystretch}{1.08}
\section{Implementation details}
\label{app:implementation}

\noindent\textbf{Task-specific fine-tuning.}
We train four independent LoRA adapters per ALLM, one for each question in Appendix~\ref{app:prompts}. All four runs start from the same frozen base weights and use the same EchoFake clips. We evaluate each adapter on the full development split after every epoch. We keep the earliest epoch with the highest accuracy for that task and reuse the selected adapter on all four test sets. We use the same random seed for all 20 runs.

\medskip
\noindent\begin{minipage}{\linewidth}
\captionof{table}{Shared training settings for the 20 independent SFT runs.}
\label{tab:apptraining}
\centering
\begin{tabular*}{\linewidth}{@{\extracolsep{\fill}}llll@{}}
\toprule
Setting & Value & Setting & Value \\
\midrule
LoRA rank / $\alpha$ / dropout & 64 / 16 / 0.05 & Optimizer / weight decay & AdamW / 0.1 \\
Peak learning rate & $10^{-5}$ & Maximum gradient norm & 1.0 \\
Schedule & Linear warmup and decay & Warmup & 1\% (16 steps) \\
Nominal effective batch size & 128 & Training epochs & 5 \\
Model precision & bfloat16 & Random seed & 42 \\
\bottomrule
\end{tabular*}
\end{minipage}

\pagebreak[4]
\renewcommand{\arraystretch}{1.18}
\noindent\textbf{Adapter placement.}
We apply LoRA to linear layers in the audio encoder, the audio--language interface, and the language model, including both attention and feed-forward layers. The interface includes any projection inside the audio encoder. We count each layer once. Gemma has no separate audio encoder, so we adapt its audio embedding and language model. Kimi's discrete audio tokenizer stays frozen while its continuous speech encoder receives LoRA updates.

\medskip
\noindent\begin{minipage}{\linewidth}
\captionof{table}{LoRA coverage and checkpoint selection. Counts refer to adapted linear layers and trainable parameters per task. The last four columns give the selected epoch for Source (S), Presentation (P), Authenticity (A), and Joint (J).}
\label{tab:appcoverage}
\centering
\begin{tabular*}{\linewidth}{@{\extracolsep{\fill}}lcccccccc@{}}
\toprule
\multirow{2}{*}{ALLM} & \multicolumn{3}{c}{Adapted linear layers} & \multirow{2}{*}{Trainable (M)} & \multicolumn{4}{c}{Selected epoch} \\
\cmidrule(lr){2-4}\cmidrule(l){6-9}
 & Encoder & Interface & LLM & & S & P & A & J \\
\midrule
Qwen2.5-Omni-3B & 192 & 1 & 252 & 167.13 & 4 & 4 & 4 & 5 \\
Step-Audio-2-mini & 192 & 2 & 196 & 209.24 & 4 & 5 & 3 & 5 \\
Kimi-Audio-7B-Instruct & 192 & 2 & 196 & 209.68 & 5 & 5 & 4 & 4 \\
Gemma-4-12B-it & 0 & 1 & 328 & 262.56 & 5 & 5 & 5 & 5 \\
SALMONN-2-8B & 171 & 3 & 252 & 208.04 & 4 & 5 & 5 & 5 \\
\bottomrule
\end{tabular*}
\end{minipage}

\medskip
\noindent\textbf{Audio and answer scoring.}
We average channels and resample to 16~kHz. Step-Audio and Kimi's continuous encoder process 25~s and 30~s chunks, respectively, retaining the final partial chunk. We right-pad clips shorter than 321 samples for Qwen or 1,360 samples for SALMONN-2. Gemma uses its native processor. During SFT, we compute full-vocabulary cross-entropy only on the answer letter and end-of-turn token. At evaluation, one forward pass gives the logits at the first answer position. We select the highest-scoring valid letter without sampling or parsing free text. We use the same choice set at development and test time, including on corpora with missing classes.

\section{Class distributions and scoring}
\label{app:evaluation}

Table~\ref{tab:appclips} shows how the four joint classes are distributed across splits. Both EchoFake test sets cover all four classes. ReplayDF contains equal numbers of replayed human and synthetic utterances, while ReplayFake-CN contains only replayed synthetic speech. For each task, we average F1 over the classes present in the test set (Table~\ref{tab:referenceclasses}). On ReplayDF, for example, L1 Source averages F1 for Real and Deepfake, while L1 Presentation reports F1 for Replay alone.

\medskip
\noindent\begin{minipage}{\linewidth}
\captionof{table}{Clips per split and joint label. Each clip appears once per task. Only EchoFake supplies training and development data.}
\label{tab:appclips}
\centering
\begin{tabular*}{\linewidth}{@{\extracolsep{\fill}}llrrrrr@{}}
\toprule
Corpus & Split & RD & RR & DD & DR & Total \\
\midrule
EchoFake & Train & 10,000 & 9,955 & 10,004 & 9,967 & 39,926 \\
EchoFake & Development & 1,000 & 987 & 996 & 990 & 3,973 \\
\midrule
EchoFake & Closed & 1,500 & 1,498 & 1,500 & 1,493 & 5,991 \\
EchoFake & Open & 6,400 & 6,400 & 6,400 & 6,400 & 25,600 \\
ReplayDF & Test & 0 & 26,400 & 0 & 26,400 & 52,800 \\
ReplayFake-CN & Test & 0 & 0 & 0 & 104,959 & 104,959 \\
\bottomrule
\end{tabular*}
\end{minipage}

\medskip
\noindent\begin{minipage}{\linewidth}
\captionof{table}{Reference classes included in macro-F1 for each task. All answer options remain available on every test set.}
\label{tab:referenceclasses}
\centering
\begin{tabular*}{\linewidth}{@{\extracolsep{\fill}}lllll@{}}
\toprule
Test set & L1 Source & L1 Presentation & L1 Authenticity & L2 Joint \\
\midrule
EchoFake Closed and Open & Real, Deepfake & Direct, Replay & Bona fide, Spoof & RD, RR, DD, DR \\
ReplayDF & Real, Deepfake & Replay & Spoof & RR, DR \\
ReplayFake-CN & Deepfake & Replay & Spoof & DR \\
\bottomrule
\end{tabular*}
\end{minipage}
\endgroup

\end{document}